\def\JASABlind{0}

\documentclass[12pt,letterpaper]{article}
\usepackage{comment}
\excludecomment{comment}
\usepackage[T1]{fontenc}
\usepackage[utf8]{inputenc}
\usepackage{amsmath,amssymb}
\usepackage{graphicx}
\usepackage{booktabs}
\usepackage{array}
\usepackage{float}
\usepackage{longtable}
\usepackage{xcolor}
\usepackage[round,authoryear]{natbib}
\usepackage{url}

\usepackage[letterpaper, margin=1in, footskip=0.5in]{geometry}

\usepackage{authblk}

\usepackage{caption}
\DeclareCaptionFont{singlespace}{\renewcommand{\baselinestretch}{1}\normalsize}
\usepackage[colorlinks=true,citecolor=blue,linkcolor=blue,urlcolor=blue]{hyperref}

\providecommand{\JASABlind}{1}
\newif\ifJASAanonymous
\ifnum\JASABlind=1\relax
  \JASAanonymoustrue
\else
  \JASAanonymousfalse
\fi

\def\spacingset#1{\renewcommand{\baselinestretch}{#1}\small\normalsize}
\newcommand{\draft}[1]{#1}
\newcommand{\az}[1]{#1}

\let\JASAOriginalIncludeGraphics\includegraphics
\renewcommand{\includegraphics}[2][]{%
  \IfFileExists{#2}{%
    \JASAOriginalIncludeGraphics[#1]{#2}%
  }{%
    \PackageWarningNoLine{JASA-manuscript}{Missing figure file `#2'}%
    \begingroup
      \setlength{\fboxsep}{10pt}%
      \fbox{\parbox[c][1.45in][c]{0.82\linewidth}{\centering
        \textbf{Missing figure file}\\[4pt]
        \texttt{\detokenize{#2}}\\[4pt]
        Upload the original asset at this path in Overleaf.}}%
    \endgroup
  }%
}

\newcommand{\ManuscriptTitle}{Digital twins for blood pressure during cardiac surgery: Sky bridge functional autoencoders}

\ifJASAanonymous
  \hypersetup{
    pdftitle={\ManuscriptTitle},
    pdfauthor={Anonymous},
    pdfsubject={JASA Applications and Case Studies submission}
  }
\else
  \hypersetup{
    pdftitle={\ManuscriptTitle},
    pdfauthor={Angela Zhao; Lee A. Goeddel; Charles H. Brown; Nauder Faraday; Ciprian M. Crainiceanu},
    pdfsubject={JASA Applications and Case Studies submission}
  }
\fi

\begin{document}
\spacingset{1}

\ifJASAanonymous
{
  \bigskip
  \bigskip
  \bigskip
  \begin{center}
    {\LARGE\bf Digital twins for blood pressure during cardiac surgery: Sky bridge functional autoencoders}
  \end{center}
  \medskip
}
\else
{
  \title{\bf Digital twins for blood pressure\\ during cardiac surgery:\\ Sky bridge functional autoencoders}
  \author[1,*]{Angela Zhao}
  \author[2]{Lee A. Goeddel}
  \author[3]{Charles H. Brown}
  \author[2]{Nauder Faraday}
  \author[1]{Ciprian M. Crainiceanu}
  \affil[1]{Department of Biostatistics, Johns Hopkins University, Baltimore, MD, USA}
  \affil[2]{Department of Anesthesiology and Critical Care Medicine, Johns Hopkins Hospital, Baltimore, MD, USA}
  \affil[3]{Department of Anesthesiology, Stanford University School of Medicine, Stanford, CA, USA}
  \affil[*]{Corresponding author: {\upshape azhao29@jh.edu}}
  \date{}
  \maketitle
}
\fi

\begin{abstract}
Arterial blood pressure (ABP) is measured continuously  and is a primary monitoring and clinical decision tool during cardiac surgery. Patient-level ABP data is typically collected at high resolution (e.g., $120$ Hz), consists of repeated cycles that correspond to individual heartbeats, and contains millions of observations. We introduce the first digital twin model for generating synthetic high resolution ABP data that is visually indistinguishable from the real ABP data to trained anesthesiologists. The method consists of: (1) segmenting data for hundreds of surgeries into individual heart beats; (2) using a population level functional encoder of all individual heart beats to compress the data into a small set  of uncorrelated time series of functional parameters; and (3) introducing the first parsimonious sky bridge process for capturing the dynamics of all functional encoding parameters. Once parameters are estimated, the model can be turned into a first-of-its-kind stochastic digital twin data-generating mechanism for ABP. We also show that the sky bridge process parameters are associated with patient covariates and clinical outcomes. Results indicate that second-to-second dynamics of the Mean Arterial Pressure (MAP) are more strongly associated with patient characteristics than mean MAP or minute-to-minute dynamics of MAP.\end{abstract}


\vfill
\newpage
\spacingset{2}

\section{Introduction}
\label{sec1} 
Nowhere is the veil separating life and death more palpable and transparent than in the cardiac surgery operating room. Imagine a patient during a six-hour coronary artery bypass operation. Their heart was stopped with an injection of potassium and they are kept alive by a cardiopulmonary bypass (CBP) machine, while a group of surgeons is racing against time to repair the heart. Anesthesiologists monitor arterial blood pressure (ABP) continuously to ensure total blood perfusion, minimize organ damage, and inform treatment decisions that directly impact the outcome of surgery. ABP is measured by a pressure monitor implanted in the radial artery after anesthesia administration. The resulting data are high resolution ($120$ Hz) blood pressure time series expressed in millimeters of mercury (mmHg) that follow the quasi-periodic heart pumping process. The goal of this paper is to use data from hundreds of surgeries and provide a synthetic data generating mechanism that is indistinguishable from the real ABP data observed by clinicians during surgery. To do that we first introduce the data structure and its main characteristics.

\subsection{Data and scientific problems}\label{subsec:data_description}
\begin{figure}[htbp]
\centering\includegraphics[width=0.85\linewidth]{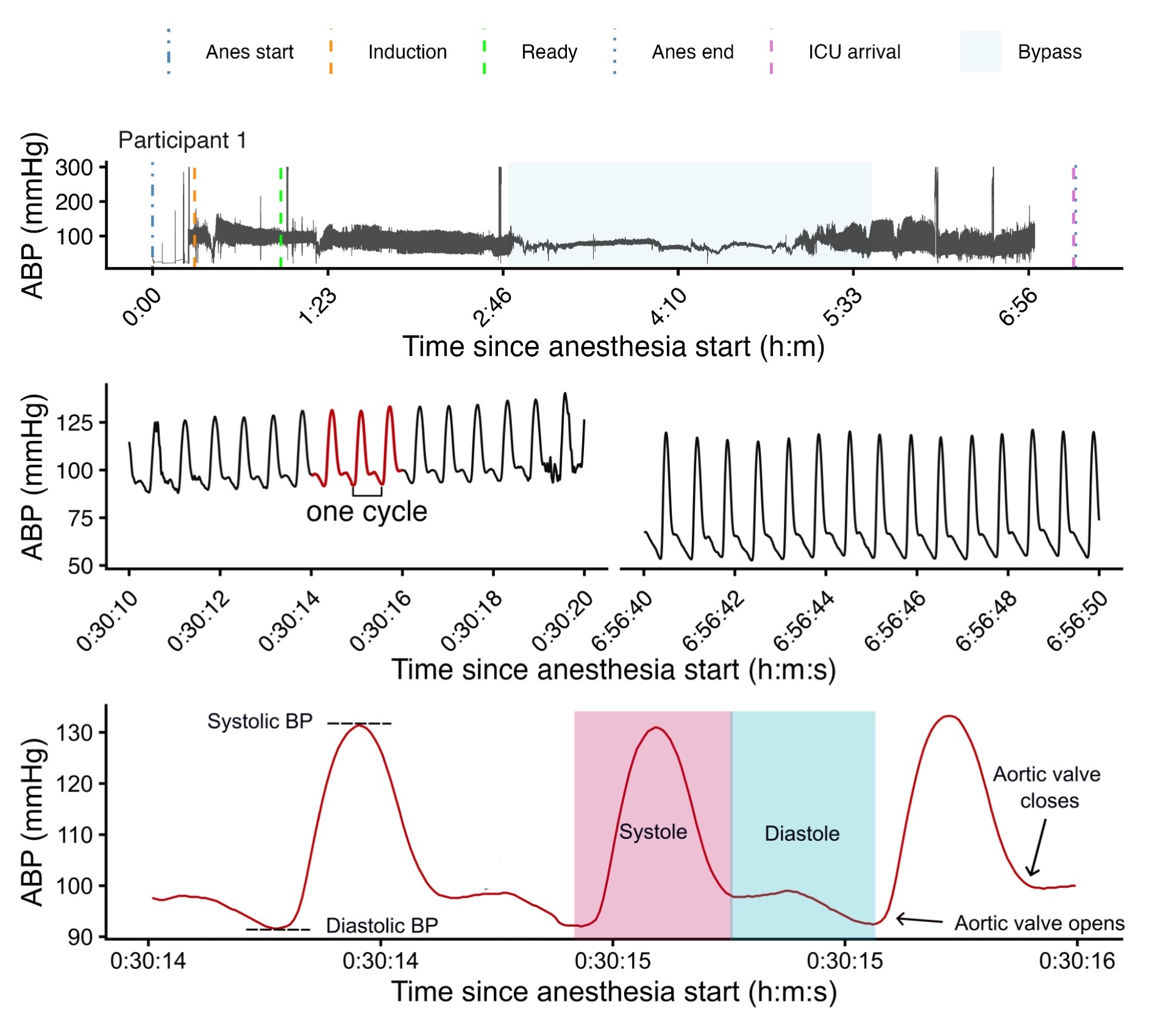}
\caption{Arterial blood pressure (ABP) waveform data from coronary artery bypass grafting (CABG)
patients illustrate the complexity and heterogeneity inherent in high-frequency biomedical time series.
(Top) 120 Hz ABP recordings for a representative patient from our cohort of 756 CABG cases. Key intraoperative
events, including anesthesia induction, readiness for incision, cardiopulmonary bypass (CPB), and ICU arrival, are annotated along the time axis. Substantial shifts in mean ABP level
and pulsatility accompany major physiological transitions, especially initiation and termination of CPB.
(Middle) Zoom into two different short waveform segments from before and after CPB to illustrate beat-
to-beat variability in shape and amplitude. There is substantial morphological heterogeneity across time. Red-colored portion corresponds to the beats labeled in the bottom plot. 
(Bottom) Anatomy of a few beats, highlighting
systolic (contraction) and diastolic (relaxation) phases, and approximate timing of
aortic valve opening and closing. Cycle boundaries are defined at local diastolic troughs identified by the
cycle-detection algorithm described in the Methods.
}
\label{fig:data}
\end{figure}

Figure~\ref{fig:data} displays the data for one cardiac surgery. The top panel presents the ABP time series as a function of time (x-axis), where time zero is the Anesthesia Start (indicated by a vertical blue line). The orange line is the start of Anesthesia Induction, the green line is the time when the patient is Ready for Surgery, the purple line is the time when the patient enters ICU, and the blue line (almost indistinguishable on this plot from the purple line) is the time when Anesthesia Ended. The blue shaded area indicates the period when the patient’s hemodynamics are maintained on the CPB machine (while the heart is stopped). The middle panels provide detailed ABP information for two ten-second periods after Anesthesia Start, one starting at $30$ minutes and $10$ seconds and one starting at $6$ hours, $56$ minutes, and $40$ seconds (near the end of surgery). The first $10$-second period contains a highlighted portion in red, which is then shown in even more detail in the bottom panel. This is a roughly two-second period that contains three cardiac cycles, where features of the ABP correspond to specific biological processes during the cardiac cycle. For example, the red shaded area in the second cardiac cycle corresponds to the systole, when the ventricles contract and pump blood into the arteries. The blue shaded area corresponds to the diastole, when the ventricles relax and allow filling with blood. Each ABP cycle begins when the aortic valve opens  (beginning of systole). The systolic blood pressure (SBP) is the maximum blood pressure measured during a cardiac cycle and the diastolic blood pressure (DBP) is the minimum blood pressure during a cardiac cycle. The dicrotic notch occurs when the aortic valve closes, marking the end of systole and beginning of diastole.

For the purpose of this paper we consider a set of $756$ coronary artery bypass grafting (CABG) surgery patients at Johns Hopkins Hospital, each with $120$ observations per second, $7{,}200$ observations per minute, or $432{,}000$ observations per hour. The average duration of each surgery was $420$ minutes. The total number of ABP data points for all $756$ surgeries exceeds $2.2$ billion. Collecting, storing, and analyzing data at this resolution is becoming increasingly more common, raises new scientific problems, and opens the potential for identifying biological signals that have clinical implications. Current standard practice does not include fine-grained quantitative analysis of the ABP, even though ABP is monitored during surgery. Instead, the mean arterial pressure (MAP) calculated over a specific interval  is used for clinical decisions. MAP is the average of the ABP signal calculated in a given time window (typically five seconds). Therefore, to date, there have not been systematic analyses of the ABP waveform and/or its potential association with clinical outcomes in a population of patients with CABG surgeries. The goal of the paper is to introduce a digital twin methodology that produces high resolution synthetic ABP signals that are visually indistinguishable from the observed data when inspected by trained anesthesiologists. The method consists of: (1) segmenting data for hundreds of surgeries into individual heartbeats; (2) using a population level functional encoder of all individual heartbeats to compress the data into a small set  of uncorrelated time series of functional parameters; and (3) introducing the first parsimonious sky bridge process for capturing the dynamics of all functional encoding parameters. Recent work has emphasized that digital twins in anesthesia and critical care should integrate patient-specific physiological data, monitoring streams, and clinical history to support individualized prediction and decision-making \citep{versyck2026digitaltwins}. Our study contributes a concrete statistical framework for one such component by modeling and generating high-resolution intraoperative ABP during cardiac surgery. We now describe the state of the art and explain why our proposed approach is the first of its kind.

\subsection{Literature review}\label{subsec:literature_review}
We first review Functional Data Analysis \citep{Crainiceanu2024,ramsay1997} methods, where each heartbeat is a functional measurement and individual heartbeats are repeated observations within the same person. Such data structures have been considered in the literature \citep{di2014,greven2010longitudinal,morris2006,Scheipl2015}, as functional data with nested structures have become increasingly common. An area of research is functional autoregressive (FAR) models  \cite{bosq2000}, which generalize the time series autoregressive (AR) processes to the case when individual observations are functions, not scalars. Consider the case when the time series of functional data is denoted by $X_t(u)$ indexed by time $t$ (say heartbeat number) and $u$ (time from the beginning of the heartbeat). While in functional data $u$ is defined over a continuum (e.g., time or space), in applications we consider a grid $u_1,\ldots,u_G$. If $\boldsymbol{X}_t=\{X_t(u_1),\ldots,X_t(u_G)\}$ denotes the $G$-dimensional vector of observations $X_t(u)$, then a FAR(p) model is the vector AR, or VAR(p) model  $\boldsymbol{X}_{t} = \sum_{k = 1}^p\boldsymbol{\Psi}_k \boldsymbol{X}_{t-k} + \boldsymbol{\varepsilon}_{t}$ \citep{Hamilton1994}. Here $\boldsymbol{\varepsilon}_{t}$ are independent random  vectors across $t$ (time) and ${\rm Cov}(\boldsymbol{\varepsilon}_{t})=\boldsymbol{\Sigma}_\epsilon$, where $\boldsymbol{\Sigma}_\epsilon$ is a covariance matrix that does not depend on $t$. This model can be fit directly, though this approach ignores the functional information in the data, including ordering of observations or smoothness assumptions about the functions or of the parameters of interest. Moreover, it is not clear what happens if data are sampled at a much higher or lower resolution within the functional domain of the data. The model is related to the function-on-function regression (FoFR) \citep{Crainiceanu2024,Ivanescu2015PenalizedFR,ramsay1997,Scheipl2015}
\begin{equation}
\label{eq:VARasFAR}
X_t(u)=\sum_{k=1}^p\int \psi_k(u,v) X_{t-k}(v)dv + \epsilon_t(u)\;,
\end{equation}
where the repeated samples of functions are over time (note the index $t$ for time instead of the index $i$ for study participant) and $\epsilon_t(\cdot)\sim {\rm GP}(0,\boldsymbol{\Sigma}_\epsilon)$ are independent (over $t$) zero-mean Gaussian Processes with covariance operator $\boldsymbol{\Sigma}_\epsilon$. Indeed, consider the discrete representation of model~\eqref{eq:VARasFAR} over the grid $u_1,\ldots,u_G$ as $X_t(u_g)=\sum_{k=1}^p\int \psi_k(u_g,v) X_{t-k}(v)dv + \epsilon_t(u_g)$. Using the Riemann sum approximation $\int \psi_k(u_g,v) X_{t-k}(v)dv\approx \sum_{h=1}^{G-1} (u_{h+1}-u_h)\psi_k(u_g,u_h) X_{t-k}(u_h)$ and constructing the $G\times G$ dimensional matrix $\boldsymbol{\Psi}_k$ with the $(g,h)$ entry equal to $(u_{h+1}-u_h)\psi_k(u_g,u_h)$, we see that the FAR model is the FoFR model up to the Riemann sum approximation of the integrals. 

While FAR is a particular case of FoFR, neither model is rich enough for our data, which consists of a population (e.g., patients) of time series (e.g., 120Hz hemodynamics data during surgery). More precisely, our data are indexed by $X_{it}(u)$ and not just $X_t(u)$.  Moreover, VAR models are multivariate models, while FoFR models are functional with the following practical consequences: (1) VAR models do not assume anything about the ordering of the entries in the vector, whereas FoFR models recognize the inherent ordering of the time index; (2) FoFR models provide natural extensions to cases when data are sampled more or less finely; and (3) FoFR provides low-rank representation of the parameters $\psi_k(u,v)$ \citep{Crainiceanu2024,Crainiceanu+Goldsmith:2010,goldsmith2010a,Ivanescu2015PenalizedFR,marxeilers1999,Scheipl2015,wahba1990,wood2006,wood2017}, which takes advantage of the ordering and proximity of observations, whereas the number of parameters for a VAR(p) model would simply explode when data are observed on a fine grid. 

A related area of research is dedicated to modeling time series of functional data, such as monthly mean temperatures at multiple locations \citep{brillinger2001}, intra-day pollution levels over multiple days \citep{hormann2015,kidzinski2025,khoo2024},  and  log-returns of the daily closing prices for S\&P 500 companies \citep{khoo2024,Pena02072016}. The origins of these ideas can be traced to \cite{brillinger2001}, who further traces them to his original paper \citep{Brillinger1964}. As Brillinger explains, ``frequency domain principal component analysis of a stationary series $X_i(\cdot)$ is a standard principal component analysis on the individual frequency components of $X_i(\cdot)$ and their Hilbert transforms.''   Note that the indexing $X_i(\cdot)$ is not in terms of time, but in terms of the repeated times series (e.g., different locations or S\&P 500 companies), whereas the argument of the function is time, $u_g$, on a particular grid.

To better understand this statement, consider the case when $X_i(u_g)=\phi X_{i}(u_{g-1})+\epsilon_i(u_g)$ is an AR(1) process in $g$, where $\epsilon_i(u_g)$ are independent identically distributed $N(0,\sigma^2_\epsilon)$. The (F)PCA on the original data $X_i(u_g)$ stored in a $N\times G$ dimensional matrix ($N$ is number of observed time series) would produce  eigenvalues that decrease very slowly and  meaningless eigenvectors. In contrast, the AR(1) spectral density is $\psi(\omega)=\sigma^2_\epsilon/\sqrt{2\pi}\{1+\phi^2-2\phi\cos(\omega)\}$, which is a smooth function of $\omega$ and fixed in $\phi$ across independent realizations of $X_i(\cdot)$. Therefore,  a separate Fourier analysis for every $i$ produces  noisy estimators of  $\psi(\omega)$ and F/PCA of these subject-specific spectral estimators (viewed as functions of the frequency, $\omega$, not of time, $t$) would produce eigenvalues that decrease fast and interpretable eigenfunctions of the spectral covariance matrix. AR processes are typical examples of when FPCA on the original data space fails; see additional details in \cite{Crainiceanu2024}. In the literature the FPCA of the spectra is sometimes referred to as Dynamic Functional Principal Component Analysis (DFPCA). This is potentially misleading, as all FPCA are ``dynamic" as a function of time, though some work better on the original data space, while others work better in the spectral space.

Additional confusion could occur in practice due to the different indexes and what they represent. For example, in the original Brillinger paper, the data consisted of different monthly mean temperatures after removing seasonality in $N=14$ different cities, so the index $i$ corresponds to location, not time. The data can thus be written as $X_i(t)$, where $i=1,\ldots,N=14$ are locations, $t$ is time, and $X_i(t)$ is temperature at time $t$ and location $i$. The cities are far from one another, which may account for the lower contemporaneous correlations across locations. This may further favor a spectral PCA. Closer locations may increasingly favor F/PCA in the observed data space.  For the intra-day pollution levels over multiple days considered in \cite{hormann2015,khoo2024,kidzinski2025}, the index $i$ stands for day, while the index $t$ stands for time within the day, though the structure is otherwise identical to the one in \cite{Brillinger1964,brillinger2001}. For the F/PCA on the observed data to not work in this situation, one would need substantial stochastic day-to-day variation, where the timing of the peaks and troughs in air-pollution are de-synchronized across days. For a frequency domain (labeled dynamic in some papers) F/PCA to work well, one would need the lengths of the peaks and troughs to be relatively stable, but not the timing. 

Thus, frequency domain (sometimes confusingly referred to as dynamic) F/PCA is F/PCA of the estimated spectra, which is obtained by projecting the observed data on a Fourier basis. With this description, frequency domain F/PCA (or DFPCA) is a particular case of functional data analysis where data is projected on a basis and further data dimensionality reduction (e.g., FPCA) is conducted on a function of the coefficients (loadings) of the projection. Of course, the success of the method will depend on whether the resulting coefficients or function of coefficients is FPCA-friendly. 

\subsection{New data structures and analytic goals require different models}\label{subsec:whynewisneeded}
We took this extensive detour through the literature to illustrate that the problem we consider requires a different and specialized set of tools. Here are the main differences: (1) the data structure and goals of the analyses for millions of heartbeats across hundreds of patients undergoing cardiac surgery are different from the data structures in our literature review; (2) individual heartbeats have a specific within-beat pattern that cannot be easily captured by within-heartbeat Fourier analysis; (3) the assumption of independence of heartbeats (over $t$ in our notation) is definitely violated locally, where adjacent heartbeats are highly correlated; (4) heartbeats within a patient during surgery are likely to be locally non-stationary, but globally stationary with slow and fast changes in distributions (temporal hemodynamics characteristics); and (5) separate analysis at the subject level will produce parameters that are not interpretable across study participants and cannot be linked to patient characteristics or health outcomes. 

We propose data generating models for populations (patients) of time series (indexed by time during individual surgery) of functional (hemodynamics data during one heartbeat) data.  The goal is for the synthetic high resolution ABP data to be visually indistinguishable 
from the real ABP data according to trained anesthesiologists, effectively creating the first digital twin for high-resolution ABP during cardiac surgery.

\section{Methods}
\label{sec2}

The structure of our modeling is based on the following steps: (1) segment data in one-second intervals starting with the beginning of each heartbeat; (2) represent the second-level data in the same low dimensional space for all study participants; and (3) model the resulting subject-level summaries using subject-specific time series models. This strategy is appealing because it deals with the extraordinary size and complexity of the data, allows for uniform interpretation of models across study participants, and can be used to generate data using an explicit, parsimonious model. This which essential for representing the full complexity of ABP data, that could include changes to medication and clinical events.   

Data segmentation is a difficult and time-consuming process, but it is not the main topic of our paper. For completeness, we have conducted visual inspection over hundreds of study participants. Here we assume that the data structure is of the type $[\{X_{it}(s):s=1,\ldots,S\},\boldsymbol{Z}_{i},T_i]$, where $X_{it}(s)$ is the arterial blood pressure (ABP) for patient $i$ at time $s/S$ within the second $t=1,\ldots,T_i$ from the beginning of anesthesia. The p-dimensional vector $\boldsymbol{Z}_{i}$ contains patient-specific covariates and $T_i$ is the length patient-specific length of surgery (from the beginning to end of anesthesia). For a patient $i$ who had a $6$-hour surgery, $T_i=6\times 60 \times 60= 21{,}660$, while $S=120$, because ABP data are measured at $120$ Hz ($120$ observations per second.)

The idea is to apply a population-level transformation function $\boldsymbol{Y}_{it}=f\{X_{it}(s):s=1,\ldots,S\}$, where $\boldsymbol{Y}_{it}$ is a vector of dimension $K<<S$ and the transformation $f(\cdot)$ does not depend on the patient $i$ or on the second $t$, and analyze the transformed data $\{(\boldsymbol{Y}_{it}:t=1,\ldots,T_i),\boldsymbol{X}_{i}\}$ using dynamic, time series models. An example of a population-level transformer function is $f\{X_{it}(s)\}=(M_{it},S_{it},D_{it})$, where $M_{it}$ is the mean arterial pressure (MAP), $S_{it}$ is the maximum (systolic blood pressure, or SBP), and $D_{it}$ is the minimum (diastolic blood pressure, or DBP) within second $t$ from the beginning of surgery for patient $i$. Here we will consider transformations $f(\cdot)$ based on population-level FPCA of the second-level data, though any other autoencoder could be used as well.

\subsection{Population-level FPCA}\label{subsec:PCA} The ABP data is first segmented in one-second intervals from the beginning of each heartbeat and then stacked by row within and across participants. We denote by $\boldsymbol{X}$ the $(\sum_{i=1}^I T_i)\times S$ dimensional data matrix with rows equal to $\{X_{it}(s):s=1,\ldots,S\}$, where $S=120$ and $\sum_{i=1}^I T_i=14{,}124{,}697$, where $T_i$ is the length of surgery expressed in seconds for patient $i$. We start by conducting FPCA on the data matrix $\boldsymbol{X}$ \citep{Crainiceanu2024,Xiao2016FACE,xiao2018} as implemented in the \texttt{R} function \texttt{refund::fpca.face} \citep{refund}. We denote by $\phi_k(\cdot)$ the estimated population-level eigenfunctions corresponding to the population eigenvalues $\lambda_k$, $k=1,\ldots,K$. Let $\boldsymbol{Y}_{it}=(\xi_{it1},\ldots,\xi_{itK})$ be the $K$-dimensional vector, where $\xi_{itk}=\int_{0}^1 X_{it}(s)\phi_k(s)ds$. Within each study participant, $i$, and for every eigenfunction, $k$, $\xi_{itk}$ is a time series indexed by $t=1,\ldots,T_i$, which counts the seconds from the beginning of surgery.  For each eigenfunction, $k$, $\xi_{itk}$ have the same interpretation across patients, $i$, while the length of each time series, $T_i$, is patient-specific. The same method can be applied to any autoencoder, as long as encoding is conducted the same way across study participants. If $K=12$, this procedure reduces the dimensionality of the data by one order of magnitude. In the next section we use parsimonious time series models to quantify the temporal variability of the scores. 

\subsection{Sky-bridge time series models for population-level encoders}\label{subsec:time_series} Consider the time series $(t,\xi_{itk})$ of FPCA scores for a fixed $i$ and $k$. To reduce notation complexity we drop the $i$ and $k$ indexes and denote by $Y_t=\xi_{itk}$. The general idea for modeling these time series is inspired by the physical representation of a suspension bridge with pylons of different heights, which we refer to as a sky-bridge (in our metaphor this is a  bridge so tall that it seems suspended in the sky). The pylons of the bridge correspond to a sub-grid of the original grid (in our example, 2-minute intervals versus the observed $1$-second intervals between observations). The spans of the sky-bridge correspond to time series models between the sub-grid time points (pylons, in our case within every $2$-minute interval). For a $6$-hour surgery there are $181$ pylons (placed at $2$-minute intervals) and $180$ bridge spans (time series of length $120$).

We now provide the technical details for the sky-bridge processes. Given a span length $C$, we define the time series $Y_{Ct}$ observed at the sub-grid $t=1,\ldots,\lfloor T_i/C \rfloor$. The times, $Ct$, are the locations of the pylons, while the observed values $Y_{Ct}$ are the heights of the pylons. Any time series model could be used to fit the sky-bridge pylon process, but here we consider the simplest such approach, an $AR(1)$ model \begin{equation}Y_{Ct}-\mu_C=\phi_CY_{C(t-1)}+\epsilon_{Ct}\;,
\label{eq:pylons}
\end{equation} where $\phi_C\in[-1,1]$ and $\epsilon_{Ct}\sim N(0,\sigma^2_C)$ are independent random variables. To be concrete, we use $C=120$ seconds, and the model is fit only to observations taken every $2$ minutes. The parameters $\phi_C$ and $\sigma^2_C$ depend both on the patient $i$ and eigenfunction $k$, so the complete notation is $\phi_{C,ik}$ and $\sigma^2_{C,ik}$, respectively; the $i$ and $k$ indexes are dropped for presentation purposes.

Conditional on the beginning $\{Ct,Y_{Ct}\}$ and end $\{C(t+1),Y_{C(t+1)}\}$ of each interval of length $C$, we first create the sky bridge span that will be anchored between the $(Ct,Y_{Ct})$ and $(C(t+1),Y_{C(t+1)})$ pylons
\begin{equation}
B_{C}(s)=Y_{s}-Y_{Ct}+\frac{Y_{C(t+1)}-Y_{Ct}}{C}(s-Ct)
\label{eq:sky_bridge}
\end{equation}
for $s=Ct, Ct + 1,\ldots, C(t+1)$, where $B_{C}(Ct)=0$ and $B_{C}(C(t+1))=0$. We propose to fit another AR(1) model to this data for $s=Ct+1,\ldots,C(t+1)-1$ 
\begin{equation}
B_{C}(s)=\psi_{B,t} B_C(s-1) + e_{B,ts}\;,
\label{eq:spans}
\end{equation}
where $\psi_{B,t}\in[-1,1]$ and $e_{B,ts}\sim N(0,\sigma^2_{B,t})$ are independent random variables. The parameters $\psi_{B,t}$ and $\sigma^2_{B,t}$ depend both on the patient $i$ and eigenfunction $k$, so the complete notation is $\psi_{B,itk}$ and $\sigma^2_{B,itk}$, respectively; the $i$ and $k$ indexes are dropped for presentation purposes.

The total number of parameters for a given patient $i$ and eigenfunction $k$ is $2+2(\lfloor T_i/C \rfloor-1)=2\lfloor T_i/C\rfloor$, where the first two parameters are for the pylon model~\eqref{eq:pylons} and the $2(\lfloor T_i/C \rfloor-1)$ parameters correspond to the $2$ additional parameters for each sky bridge span models~\eqref{eq:spans}. As in our case $C=120$, this is a further two orders of magnitude reduction in the dimensionality of the problem.  Combined with the one order of magnitude reduction obtained via the projection on the population level PCA in Section~\ref{subsec:PCA}, this results in a three orders of magnitude reduction from the original ABP data (roughly $1{,}000$ observations for one parameter). 

The framework introduced here can be extended to any other autoencoder (instead of PCA), any other model for the sky bridge pylons, and any other model for the sky bridge spans. The choices in this paper are the simplest possible ones, though, in general, stochastic or deterministic stationarity is not required, and more complex time series models can be considered both for the sky bridge pylons and spans. Moreover, uneven and/or stochastic pylon locations could be explored in future studies, but this exceeds the scope of the current paper. The reason we opted for the simplest models is because they work extremely well in our application, are modular, which allows them to adapt to local variations, and can be easily extended to incorporate additional structure, such as age or sex of the patient, or events, such as inclusion of vasoactive medication.

\section{Case Study}
\label{sec6}

We illustrate our methods on the data set described in the introduction and we cover the FPCA decomposition, sky-bridge model fitting, and association analyses between the sky bridge model parameters and surgery outcomes. This retrospective study used de-identified intraoperative ABP waveform and clinical data from patients undergoing CABG surgery at the Johns Hopkins Hospital. The use of these data was reviewed and approved by the Johns Hopkins Medicine Institutional Review Board under protocol IRB00233545, titled ``A Deep Learning Approach to Continuously Forecast Postoperative Kidney Failure During Cardiac Surgery.''


\subsection{Population level FPCA of hemodynamics data}\label{subsec:FPCA_hemo}
Our analysis starts with the matrix $\mathbf{X}$ which has $12{,}694{,}801$ rows and $120$ columns, where $\mathbf{X}_{it}$ denotes the $120\times 1$ dimensional row vector $\{X_{it}(s_1),\ldots,X_{it}(s_{120})\}$, the data for patient $i$ and bridge span between pylons $Ct$ and $C(t+1)$. Using a PCA of this matrix, we obtained that the first PC explains $\sim 50$\% of the population variability and is indistinguishable from the constant function. This indicates that the mean of each one-second interval $\overline{X}_{it}=\frac{1}{120}\sum_{g=1}^{120}X_{it}(s_g)$ is the largest component of the variability of the observed signal. This is the mean arterial pressure (MAP) and is a primary clinical measurement used for decisions during cardiac surgery. In practice, this is approximately equivalent to computing the row means for the matrix $\mathbf{X}$ and the residuals can be written as $\mathbf{X}-\frac{1}{S}\mathbf{XE}_S\mathbf{E}_S^t=\mathbf{X}(\mathbf{I}_S-\frac{1}{S}\mathbf{E}_S\mathbf{E}_S^t)$, where $\mathbf{I}_S$ is $S\times S$ identity matrix and $\mathbf{E}_S$ is the $S\times 1$ dimensional vector with all entries equal to $1$. 

Thus, we decided to analyze the MAP signals $\overline{X}_{it}$ as the first time series of scores and conduct PCA on the residual matrix $\mathbf{X}(\mathbf{I}_S-\frac{1}{S}\mathbf{E}_S\mathbf{E}_S^t)$. On this residual matrix, the first $3$ PCs explain $\sim 90$\% of the residual matrix variability (or $95$\% of the total variance when combined with MAP), the first $10$ PCs explain $\sim 99$\% of the residual matrix variability (or $99.5$\% of the total variance when combined with MAP). To our knowledge, this has not been shown or quantified before. 

\begin{figure}[htbp]
\centering\includegraphics[width=0.9\linewidth]{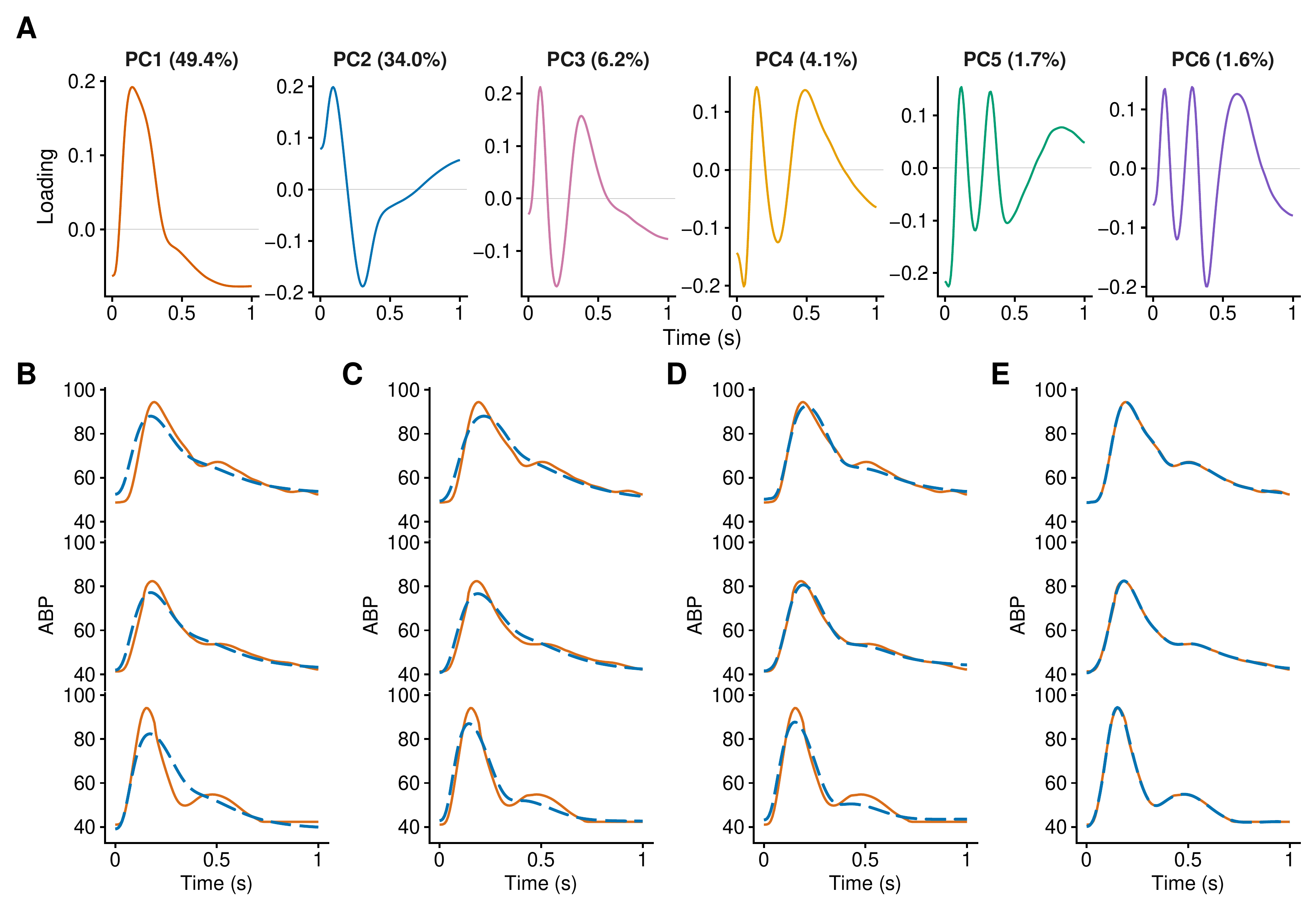}
\caption{Panel A: first six population level PCs after MAP subtraction. Panels B-E: three one-second intervals (solid orange lines) and reconstructions (dashed blue lines) based on:  MAP with PC1 (panel B); MAP, PC1 and PC2 (panel C);  MAP plus PC1-PC3 (panel D); MAP, PC1-PC12 (panel E).}
\label{fig:fpca1}
\end{figure}

Panel A in Figure~\ref{fig:fpca1} displays the first six PCs (after removing MAP). All these PCs have a mean close to zero, and the first PC (explaining $49$\% of the $50$\% remaining variability after removing MAP) looks like the prototypical ABP waveform; see Figure~\ref{fig:data}. A person with a positive score on the second PC would have a higher ABP at the beginning of the systole and a much lower ABP at the end of the systole (note the large positive value at the beginning of the interval contrasting with the large negative value around $0.25$ seconds from the beginning of the beat). Instead of going through the interpretation of each PC, we build up intuition by reconstructing three random one-second intervals. Panels B, C, D, and E in Figure~\ref{fig:fpca1} display these intervals as orange solid lines in each panel. The dashed blue lines display the reconstruction of each cycle based on MAP and PC1 (panel B), MAP, PC1 and PC2 (panel C), MAP, PC1-PC3 (panel D), and MAP, PC1-PC12 (panel E). The reconstruction is very good for MAP, PC1-PC3 and visually indistinguishable from the real data for MAP, PC1-PC12.

\begin{figure}[htbp]
\centering\includegraphics[width=0.9\linewidth]{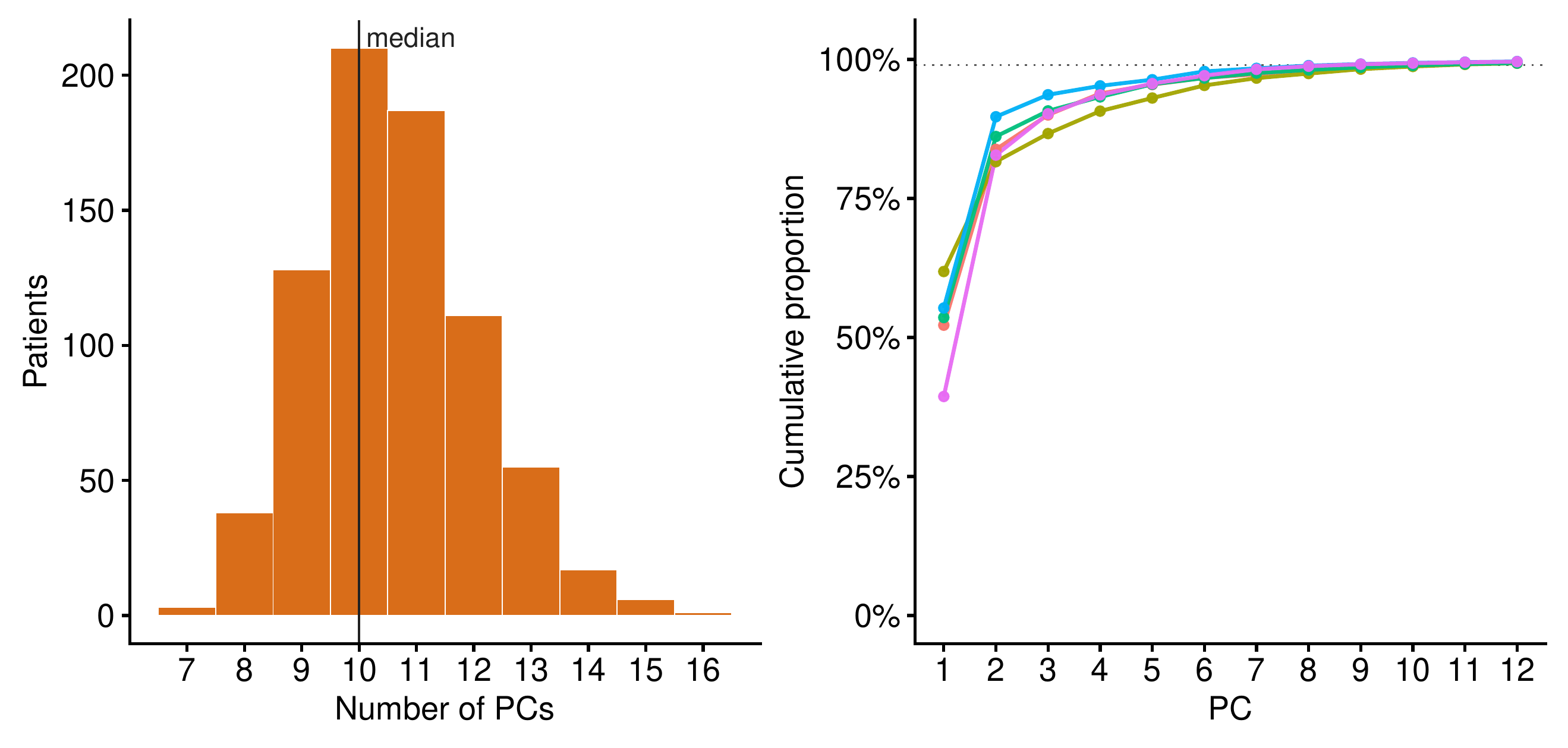}
\caption{(Left) Histogram of the number of PCs needed to explain 99\% of variance at the patient-level. (Right) Cumulative proportion of within-patient variance explained for five unique individuals.}
\label{fig:fpca2}
\end{figure}

The left panel in Figure~\ref{fig:fpca2}  displays the histogram of the number of PCs that explain $99$\% of the patient-level variance after MAP subtraction. This is important, as the PCs were obtained by maximizing the population, not patient, level variability. Results indicate that the first $10$ population PCs explain $99$\% of the variability for more than $50$\% of the subjects and the first $12$ PCs explain  $99$\% of the variability at the subject level. In the future, this suggests that patients with completely different, potentially outlying, data could be identified by focusing on patient-level data that requires a larger number of population-level PCs (say $>15$) to explain a given proportion (say $99$\% of the variability). The right panel displays the cumulative variability explained for five individuals by each of the first $12$ population level PCs (after MAP subtraction), complementing the left panel.

\subsection{Sky bridge model fitting for one patient}\label{subsec:sky_bridge_hemo}
After performing FPCA, we end up with a $K\times T_i$ dimensional matrix of scores, $\mathbf{\Xi}_i$, for each patient $i$ where $K$ is the number of population level PCs retained for encoding (plus MAP) and $T_i$ is the surgery length expressed in seconds (number of bridge spans). For a six hour surgery, $T_i=21{,}600$ (no reduction in the number of rows at the patient or population level), though $K<<120$ (one order reduction in the dimensionality of the second-level data). Denote by $\xi_{itk}$, the PC score for patient $i$, second $t$, and PC $k$. By Kosambi–Karhunen–Lo\`eve (KKL) \citep{kosambi,karhunen1947,loeve1978} decomposition, one expects the columns of the matrix $\mathbf{\Xi}_i$ to be uncorrelated, which can be tested empirically. We will fit a separate sky-bridge process to each column of the matrix $\mathbf{\Xi}_i$. 

\begin{figure}[htbp]
\centering\includegraphics[width=0.95\linewidth]{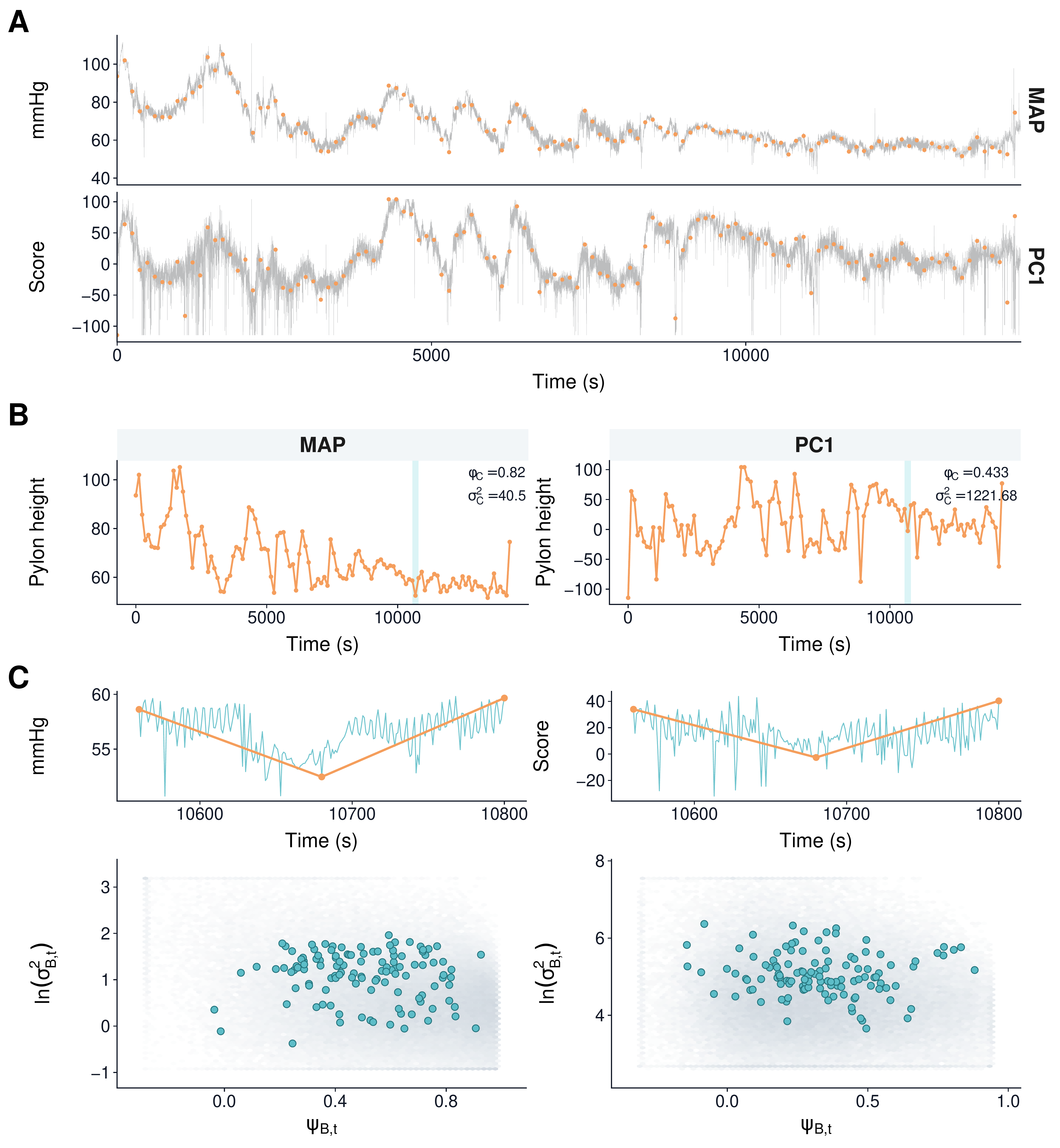}
\caption{Panel A: MAP and PC1 scores (gray lines) and pylons (orange dots). Panel B:  pylon processes and AR(1) parameter estimators. Blue ribbons correspond to a four-minute interval displayed in Panel C. Panel C, top panels: two sky bridge spans over three pylons ($4$ minutes). Panel C, bottom panels: AR(1) parameter estimators for all bridge spans (blue dots) superimposed over the parameter estimators for the entire study population (blue background).}
\label{fig:pylons}
\end{figure}

Here we illustrate the approach for MAP (scores on the constant function) and PC1 of the residual matrix (after MAP is removed). Panel A in Figure~\ref{fig:pylons} displays the 1-second resolution MAP and PC1 scores for one patient over the course of surgery. In both plots, the orange points indicate the pylons $(Ct,\xi_{Ct})$ (both the $i$ and $k$ indexes are omitted for simplicity here). Panel B in Figure~\ref{fig:pylons} displays the observed data at the pylons only for MAP (left panel) and PC1 score (right panel). For MAP the 
estimated $AR(1)$ model coefficients are $\widehat{\phi}_{C}=0.82$ (lag $1$ correlation) and residual standard deviation $\widehat{\sigma}_{C}=6.36$ mmHg. For PC1 scores, $\widehat{\phi}_{C}=0.43$ (lag $1$ correlation) and $\widehat{\sigma}_{C}=34.95$. In both sub-panels of Panel B, a thin shaded blue area indicates the location of the same two $2$-minute intervals spanning three pylons. Panel C displays the second-level data (blue solid line)  in this $4$-minute interval for MAP (left) and PC1 scores (right), and the three corresponding pylons are indicated by three orange dots connected by orange lines. For each of the $\lfloor{T_i/C}\rfloor-1$ ($179$) bridge spans we fit a different AR(1) process. The $179$ pairs of bridge span parameter estimates $\{\widehat{\psi}_{B,t},\log(\widehat{\sigma}^2_{B,t})\}$ are displayed as blue dots; the barely visible blue shade in the background is a representation of the density of these pairs across all patients.  

\begin{figure}[htbp]
\centering\includegraphics[width=0.95\linewidth]{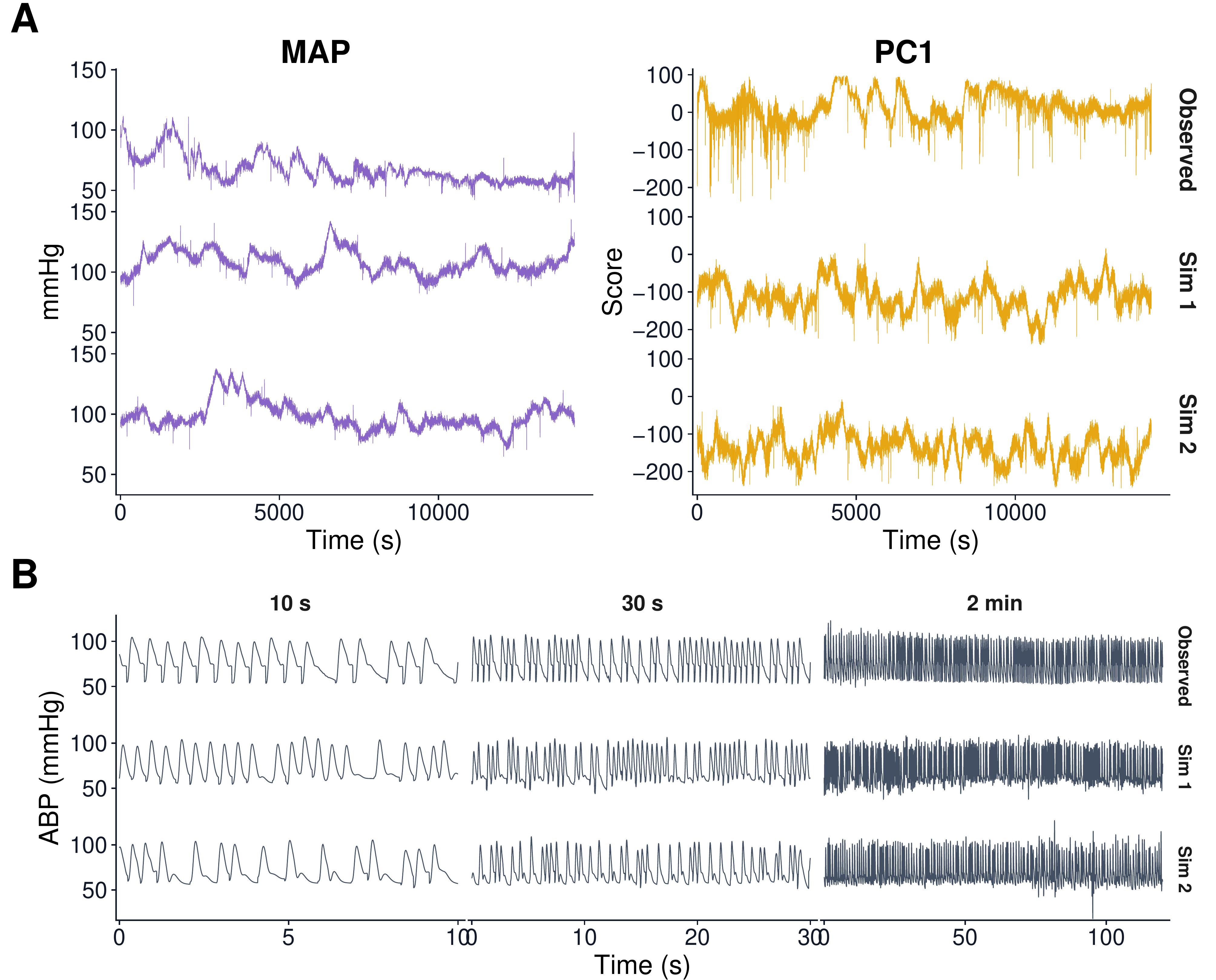}
\caption{Panel A: observed MAP and PC 1 score time series (first row) and simulated MAP and PC1 time series using the sky-bridge model (second and third row). Panel B: observed (first row) and simulated (second and third row) ABP waveforms using sky bridge processes $10$-s, $30$-s, and $2$-min segments.}
\label{fig:pylons2}
\end{figure}

The fitted sky-bridge process can be used to generate infinitely many digital twins of the observed blood pressure. For each participant and each of the $K+1$ time series, pylons $\widehat{Y}_{Ct}$ are sampled from an $AR(1)$ model using the estimated parameters $(\widehat{\phi}_{C},\widehat{\sigma}_{C}^2)$. Once the sky bridge pylons are set (simulated), sky bridge spans are constructed (simulated) by sampling from an $AR(1)$ model with parameters    $(\widetilde{\psi}_{B,t},\widetilde{\sigma}_{B,t}^2)$. The parameters can be obtained by resampling from the distribution of estimators or by sampling from a bivariate Normal distribution fit to the $\{\widehat{\psi}_{B,t},\log\{\widehat{\sigma}_{B,t}^2)\}$. Here we chose the former and will leave the latter for future work. Then, the sky bridge span can be reconstructed using the combination of the sampled pylons and bridge spans \eqref{eq:sky_bridge}. As data contains outlying observations, we introduce a number of $0$, $1$, or $2$ outliers per sky bridge,  with probabilities $0.85$, $0.05$, and $0.10$. To understand just how effective this approach is, Panel A in Figure~\ref{fig:pylons2} displays the real MAP and PC1 scores (top panels) together with two simulated MAP and PC1 scores time series (middle and bottom panels). 

While the MAP time series can be inspected and described, the PC1 scores (and PC2-PC12 scores), do not have a ready interpretation, especially in these long time series. Therefore, we show how the actual reconstructed ABP time series looks like using sky bridges on all PCs (in addition to MAP). The reconstructed arterial waveforms are in the original high-dimensional parameter space with $120$ observations per second. The top sub panels in Panel B in Figure~\ref{fig:pylons2} displays ABP data in three segments of length $10$ seconds, $30$ seconds, and $2$ minutes, respectively. The middle and bottom panels in Figure~\ref{fig:pylons2} display digital twins of the same data. Note that if we did not indicate exactly which is which, it would be very difficult to say which data actually belongs to a patient. The extraordinary thing about the digital twins is that we can generate them ad infinitum while closely following the observed patterns. Sky bridges also produce the parameters that describe the pylon processes, which can be viewed as long range dynamics, while the bridge spans provide estimators of the short term dynamics.  In Section~\ref{subsec:association_with_outcomes} we will investigate whether these parameters are associated with patient characteristics and health outcomes. 

\subsection{Sky bridge model fitting for all patients}\label{subsec:sky_bridge_pop}

\begin{figure}[htbp]
\centering\includegraphics[width=0.95\linewidth]{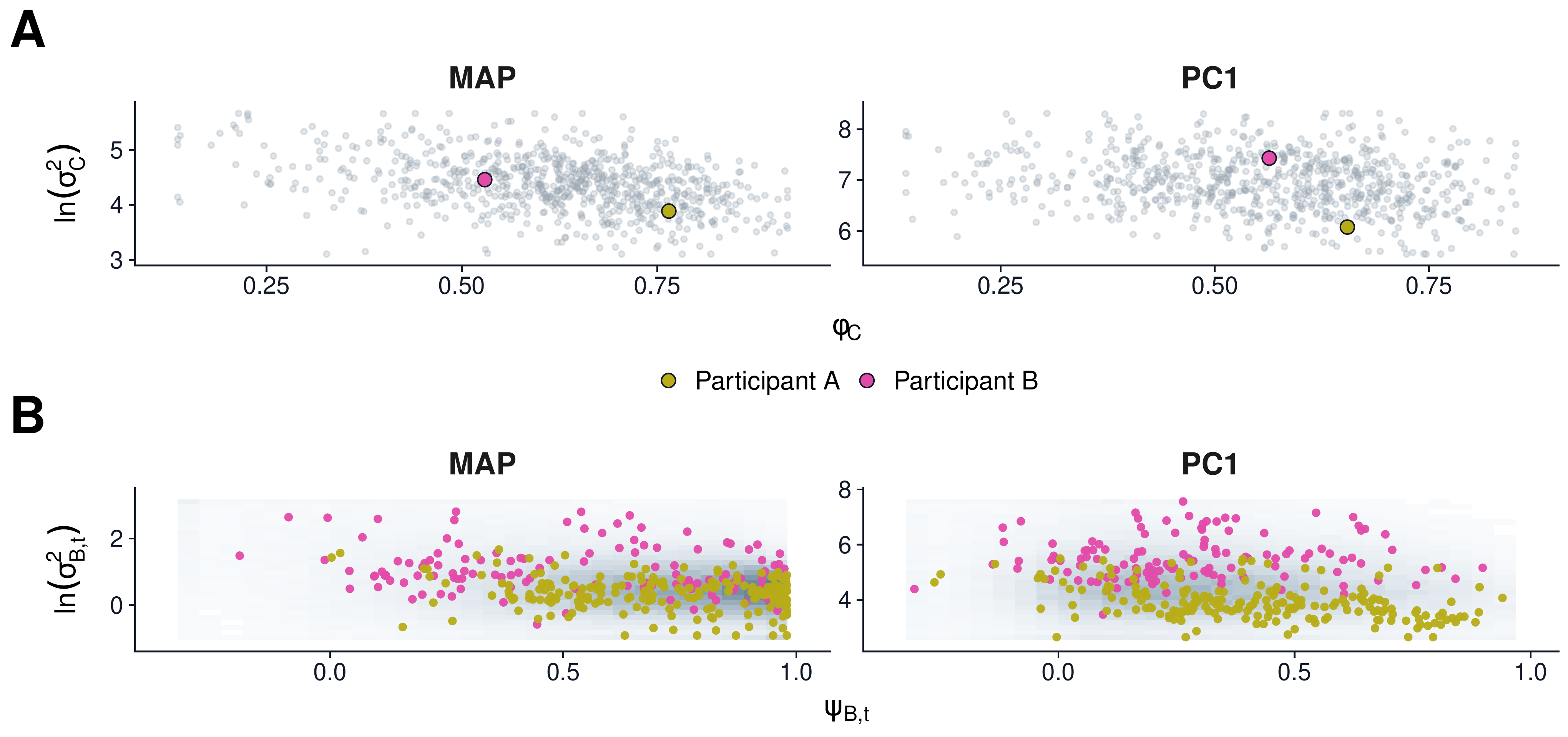}
\caption{Panel A: Scatter plots of the patient-specific  AR(1) parameters $(\log\widehat{\sigma}^2_{C,i}, \widehat{\phi}_{C,i})$ of the pylons process. Each dot corresponds to a person, two patients are highlighted using color. Panel B: Scatter plots of the patient-specific  AR(1) parameters $(\log\widehat{\sigma}^2_{B,it1}, \widehat{\psi}_{B,it1})$ of the bridge spans. Each dot corresponds to a bridge span, multiple dots correspond to one person.}
\label{fig:pylons_pop}
\end{figure}

Using the same technique described in Section~\ref{subsec:sky_bridge_hemo}, we fit the sky-bridge model to all $756$ patients using the same population-level $K+1=13$ encodings. Panel A of Figure~\ref{fig:pylons_pop} displays the bivariate distribution of AR(1) model parameters for the pylons processes $\{\widehat{\phi}_{C,i},\log(\widehat{\sigma}^2_{C,i})\}$ for MAP (left sub panel) and PC1 scores (right subpanels), respectively. These parameters are indexed by the patient $i$ for disambiguation, as we have one estimated pair of parameters for every patient-specific pylon process. Two patients are highlighted within the sub panels in Panel A as a magenta and green point. These patients are different from the patient whose data was analyzed in Section~\ref{subsec:sky_bridge_hemo}.

Panel B of Figure~\ref{fig:pylons_pop} displays the distribution of the estimated parameters $\{\widehat{\phi}_{B,it1},\log(\widehat{\sigma}^2_{B,it1})\}$ for the bridge spans for all study participants. We added the indexing by patient $i$ for disambiguation.  For the same patients highlighted in Panel A, we highlight the estimators for their bridge spans. As there are many bridge spans and one pylon structure, there is only one point per patient in Panel A and many points per person in Panel B. In the background of sub panels in Panel B one can notice a gray cloud of points, which is the collection of all estimators for all study participants.  

\begin{figure}[htbp]
\centering\includegraphics[width=0.95\linewidth]{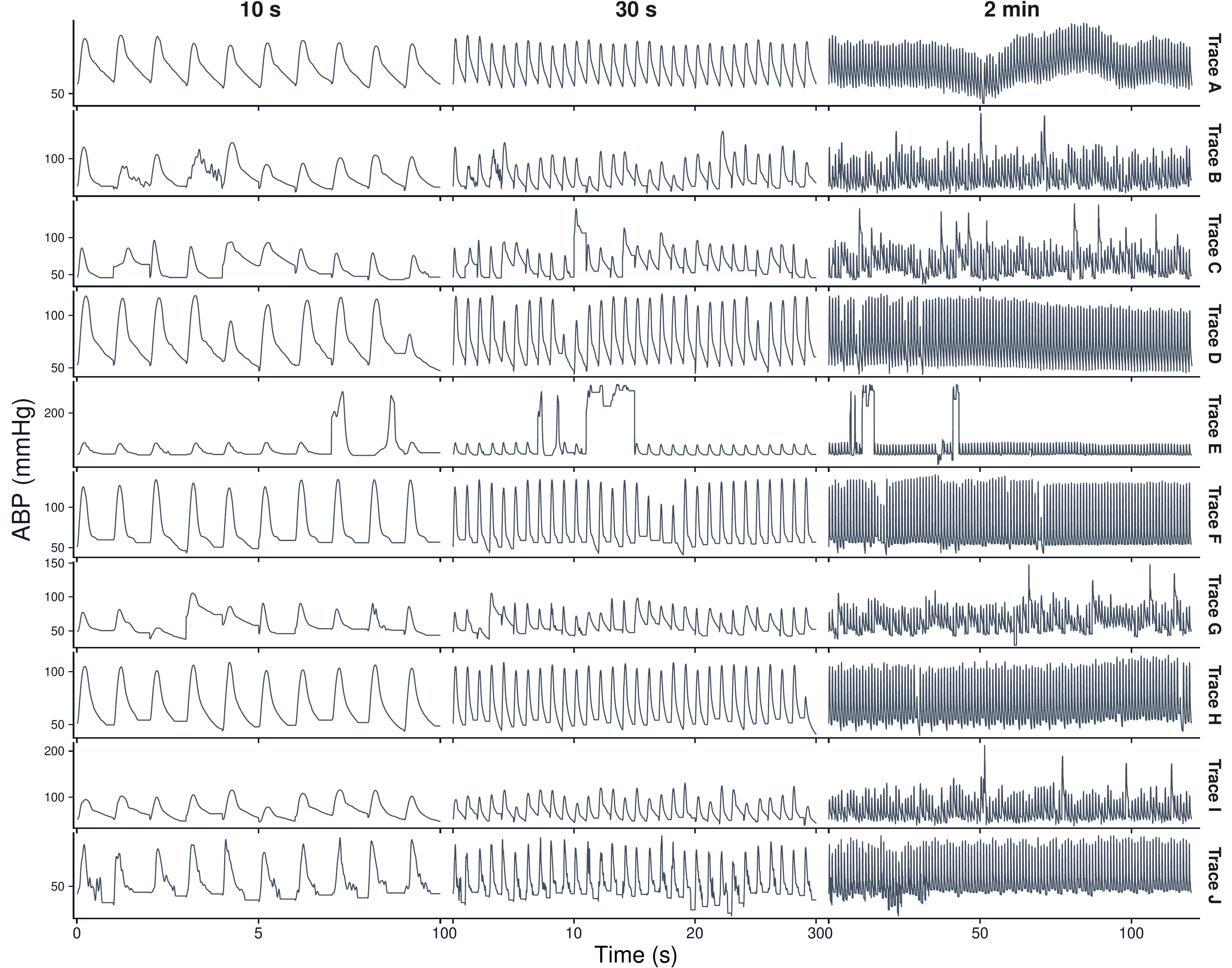}
\caption{Digital twin simulated examples in 10-second, 30-second, and 2-minute segments for readability. Perhaps with some real, observed traces.}
\label{fig:sim_pop}
\end{figure}

For the two highlighted patients, we simulated digital twins based on the same methods described in Section~\ref{subsec:sky_bridge_hemo}. Figure~\ref{fig:sim_pop} displays the digital twins and we may or may not have added real data. We leave it as an exercise to decide whether any of the traces is real. If yes, then which ones, and why?

\subsection{Association between sky bridge parameters and patient characteristics}\label{subsec:association_with_outcomes}

Our digital twin methodology compresses the high-resolution subject-specific data $X_{it}(s)$ into: (1) $2K$ parameters $\{\widehat{\phi}_{C,ik},\log(\widehat{\sigma}^2_{C,ik})\}$, $k=1,\ldots,K$ describing the macro (long range or global) dynamics of the pylon processes; and (2) $2K(\lfloor{T_i/C}\rfloor-1)$ parameters $\{\widehat{\psi}_{B,itk},\log(\widehat{\sigma}^2_{B,itk})\}$, for $t=1,\ldots,\lfloor{T_i/C}\rfloor-1$ and $k=1,\ldots,K$ describing the micro (short range or local) dynamics of all bridge span processes. We added back the parameter indexing to highlight their dependence on the study participant $i$, functional principal component $k$, and bridge span $t$. We have shown that the sky bridge processes corresponding to these parameters can be used to generate digital twins of the observed data. Now, we turn our attention to studying whether the parameters are associated with biological and clinical outcomes. For the parameters $\{\widehat{\phi}_{C,ik},\log(\widehat{\sigma}^2_{C,ik})\}$ conducting  association studies is straightforward. However, for the parameters $\{\widehat{\psi}_{B,itk},\log(\widehat{\sigma}^2_{B,itk})\}$ it is not, as the number of parameters varies with study participant (every participant has a different length of surgery, hence a different number of bridge span parameters). Therefore, we summarize these parameters to the mean and standard deviation of their distributions over all subject-specific bridge spans $t$. Other moments and summaries of the distribution can be, and are, considered in the supplementary materials. For example, 
$${\rm Mean}(\widehat{\psi}_{B,itk})=\frac{1}{\lfloor{T_i/C}\rfloor-1}\sum_{t=1}^{\lfloor{T_i/C}\rfloor-1}\widehat{\psi}_{B,itk}\;,$$
with similar definitions for the other summaries.

We considered the following patient biological and clinical outcomes: age, heart failure, diabetes, sex, hemoglobin, and ejection fraction. Each patient characteristic was considered in a separate univariate regression for one subject-specific MAP parameter at a time. The parameters included the fitted mean MAP, \(\widehat{\mu}_{C,i}\); \(\widehat{\phi}_{C,i1}\) (long-range correlation); \(\log(\widehat{\sigma}^2_{C,i1})\) (long-range error variation); \(\mathrm{Mean}(\widehat{\psi}_{B,it1})\) (average short-range correlation); \(\mathrm{SD}(\widehat{\psi}_{B,it1})\) \ (variation of short term correlations); \(\mathrm{Mean}\{\log(\widehat{\sigma}^2_{B,it1})\}\) (average short-range error variation); and \(\mathrm{SD}\{\log(\widehat{\sigma}^2_{B,it1})\}\) (standard deviation of short-range error variation). The analytic data set contained $754$ patients; each model was fit to the patients with non-missing values for the relevant clinical characteristic. 

\begin{figure}[htbp]
\centering\includegraphics[width=0.95\linewidth]{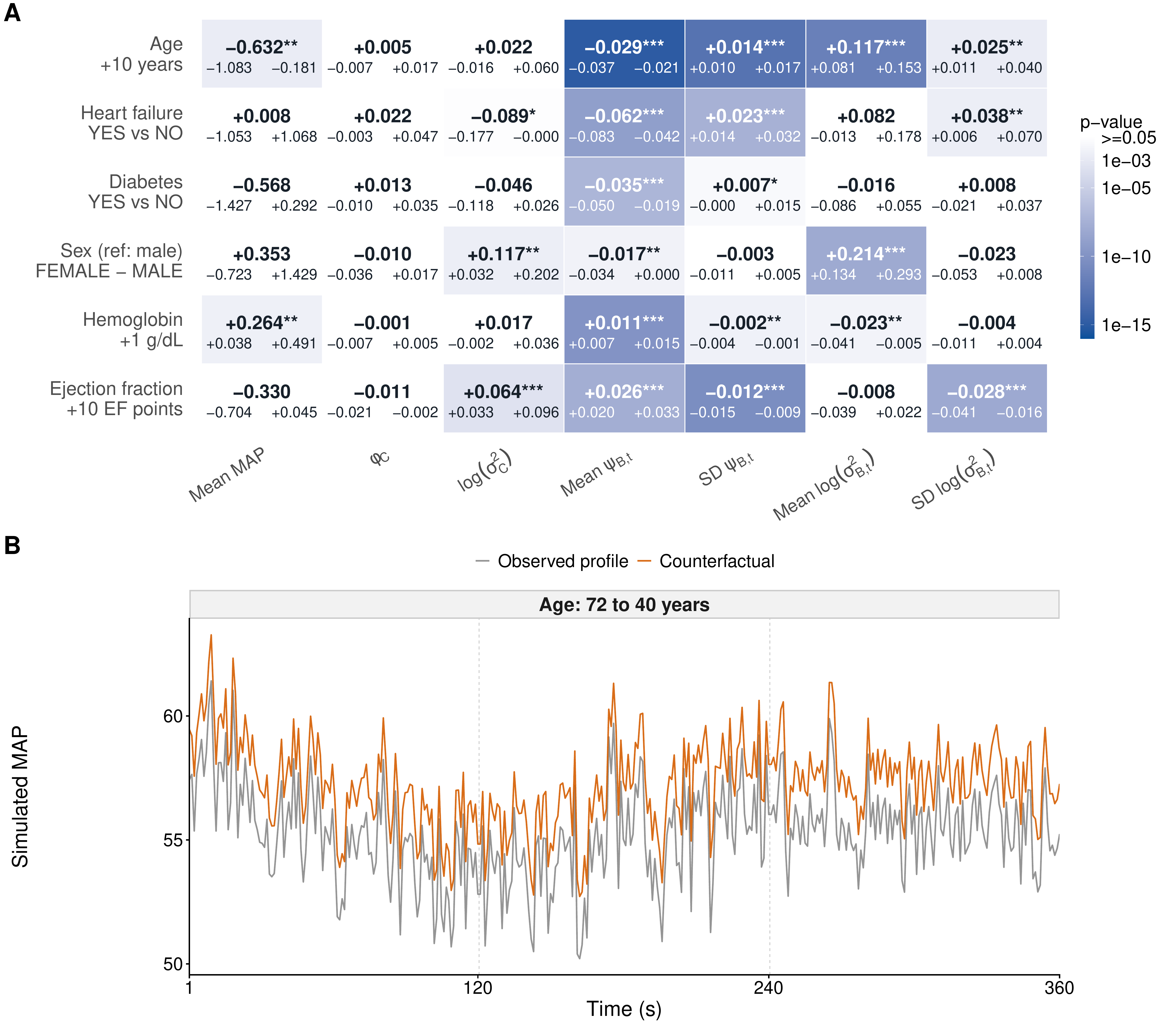}
\caption{Panel A. Point estimates and $95$\% pointwise confidence intervals (lower and upper limits beneath each point estimate) for the association between sky bridge parameters and patient characteristics. Color intensity corresponds to the p-value, one asterisk corresponds to a p-value  $<0.05$, two asterisks to a p-value $<0.01$, and three asterisks to the Bonferroni significance at $0.05/42=0.00119$. Panel B. MAP for two digital twins: a $72$- and  $40$-year-old, who are otherwise identical (the difference is a shift of $2$ mmHg throughout the surgery).}
\label{fig:ar_bio}
\end{figure}

Panels A and B of Figure~\ref{fig:ar_bio} display the point estimates and $95$\% confidence intervals for the estimated associations between the MAP (\(k=1\)) parameters (columns)  and patient characteristics (rows). Tile color denotes the unadjusted p-value, one asterisk denotes an unadjusted p-value below $0.05$, two asterisks denote a p-value below $0.01$, and three asterisks denotes a  p-value below the Bonferroni-corrected threshold $0.05/42=0.0012$. Note that the Bonferroni correction is likely very aggressive here, as the tests are  highly correlated. Indeed,  all analyses are conducted on the same study participants, and both the predictors and hemodynamics parameters are likely to be highly correlated. The problem of constructing exact confidence intervals that are correlation and multiplicity adjusted (CMA) \cite{Crainiceanu2024} exceeds the scope of this paper.

Results indicate widespread and complementary associations (many blue tiles) with some very strong associations (a few dark blue tiles). We go over some of these associations in the order of the estimated strength of associations. Age is associated with the mean of the short term correlation (p-value=$9.99\times 10^{-16}$), the standard deviation of the short term correlation (p-value=$1.47\times 10^{-13}$), and the mean of the short term residual variance (p-value=$2.01\times 10^{-12}$). Ejection fraction was associated with the standard deviation of the short term correlation (p-value=$3.40\times 10^{-11}$). Hemoglobin was associated with the mean of the short term correlation (p-value=$1.06\times 10^{-10}$). Heart failure was associated with the mean of the short term correlation (p-value=$9.58\times 10^{-10}$). Ejection fraction was also associated with the standard deviation of the short term residual variance (p-value=$6.52\times 10^{-9}$) and sex was associated with the mean of the short term residual variance (p-value=$8.89\times 10^{-9}$). Ejection fraction was associated with the mean of the short term correlation (p-value=$1.72\times 10^{-8}$), heart failure with the standard deviation of the short term correlation (p-value=$3.49\times 10^{-8}$), and diabetes with the mean of the short term correlation (p-value=$7.93\times 10^{-8}$). Ejection fraction was associated with long range residual variation (p-value=$3.05\times 10^{-4}$). Age was associated with the standard deviation of the short term residual variance (p-value=$0.0016$) and Mean MAP (p-value=$0.0018$). Sex was associated with long range residual variation (p-value=$0.0024$), and heart failure was associated with the standard deviation of the short term residual variance (p-value=$0.0025$). Age and hemoglobin were the only outcomes associated with Mean MAP (p-values=$0.0018$ and $0.0034$, respectively). Hemoglobin was also associated with the standard deviation of the short term correlation (p-value=$0.0040$), sex with the mean of the short term correlation (p-value=$0.0054$), hemoglobin with the mean of the short term residual variance (p-value=$0.0057$), diabetes with the standard deviation of the short term correlation (p-value=$0.016$), and heart failure with long range residual variation (p-value=$0.034$).

In general, the short term variability of MAP exhibits much stronger associations with patient characteristics than Mean MAP (the standard of clinical care) and the long-term dynamics of MAP. Higher short term average correlation, ${\rm Mean}(\widehat{\psi}_{B,it1})$, and lower standard deviation of the short term correlation, ${\rm SD}(\widehat{\psi}_{B,it1})$, correspond to younger age, reduced odds of having heart failure, reduced odds of having diabetes, having higher hemoglobin, and a better ejection fraction. {\it Thus, higher and consistent correlation of second-to-second MAP measurements within $2$-minutes intervals is associated with younger age and positive health outcomes.} Higher short term average residual variance, \(\mathrm{Mean}\{\log(\widehat{\sigma}^2_{B,it1})\}\), is associated with older age and more adverse baseline disease states. Recall that $\log(\widehat{\sigma}^2_{B,it1})$ is the log variance of the short term MAP after removing the second-to-second correlation.  Higher short term standard deviation of the residual variance,  \(\mathrm{SD}\{\log(\widehat{\sigma}^2_{B,it1})\}\), is associated with higher age, increased odds of having heart failure, and reduced ejection fraction. {\it Therefore, the residual second-to-second variance of MAP after removing the second-to-second correlation within the $2$-minute MAP intervals and its  stability across the $2$-minute MAP intervals are associated with older age and  adverse health effects.} These associations are novel and point to strong associations in the second-to-second dynamics of MAP, much stronger than in the minute-to-minute variability of MAP.   Here we present only results for MAP, though the same analyses can be extended  to the other PCs (\(k>1\)), which would further extend the close-up look at the ABP signal. We provide these results in the  supplementary materials, but discussing all results exceeds the scope of our paper. 

The association between the sky bridge parameters and covariates can be used to further refine the digital twin methodology because the sky bridge processes are the combination of many simple stochastic models. These models depend on parameters that in turn may depend on patient characteristics. This dependence is built in directly to produce personalized digital twins. Indeed, let us consider a simple example when we want to change the age of the digital twin from $72$ to $40$ years and assume that the only effect is in average MAP. Panel B of Figure~\ref{fig:ar_bio} displays the two digital twins for $6$ hours, one for a $40$-year old (orange line) and one for a $72$-year old (gray line). The difference in this case is a shift in mean MAP of $32\times (-0.632)/10\approx 2$ mmHg at every time point during surgery. Of course, our results point to much more complex associations through multiple MAP parameters. These unprecedented results are possible because complexity is decomposed into a sequence of simple models, whose parameters are associated with patient characteristics, which in turn allows for complex associations to be included in the digital twins. Similar effects may occur due to clinical decisions during surgery (e.g., giving fluids or vaso-active medication). We do not provide these results here, though work is under way.


\section{Discussion}
\label{sec4}
Our paper provides three major contributions. First, it provides a practical definition of digital twins as a data generating mechanism that simulates data (e.g., high-resolution ABP) that are indistinguishable from the real data to trained professionals (e.g., trained anesthesiologists).  This much-needed definition is  more practical and implementable than the current definition from \cite{nasem2024digitaltwins}, which states: ``A digital twin is a set of virtual information constructs that mimics the structure, context, and behavior of a natural, engineered, or social system (or system-of-systems), is dynamically updated with data from its physical twin, has a predictive capability, and informs decisions that realize value. The bidirectional interaction between the virtual and the physical is central to the digital twin." Second, we provide a multi-stage data analytic and generating platform that combines: (1) dimensionality reduction of the second-level ABP data; (2) sky-bridge processes that consist of a combination of long-range (sky bridge pylons) and short-range (sky bridge spans) parsimonious, data generating models; and (3) potential  associations between parameters of the sky bridge processes and patient characteristics, which can be used to further refine the digital twin framework. Third, we show that short-range dynamics (second-to-second) of MAP exhibit stronger associations with patient characteristics than mean MAP (over the course of surgery) and long-range (minute-to-minute) dynamics of MAP. These results have direct implications for clinical practice, were unexpected before we started our research, and are easy to translate into clinical practice. 

Most importantly, our approach has opened many directions of future research that could ultimately have consequential implications for cardiac surgery. In particular, given the definition of digital twins, testing whether ``simulated data are indistinguishable from the real data by trained professionals" requires the development of reader studies \citep{sweeney2013oasis} that are designed specifically and refined using domain-specific knowledge. Moreover, studying the associations between additional PC scores and patient characteristics (not just mean MAP) could reveal unexpected results that could  further refine the digital twins framework. This could be further extended to study the effects of interventions (e.g., vaso-active medication) during cardiac surgery. Luckily, vasoactive medication is highly regulated during cardiac surgery and precise timing and doses are required to be recorded. Finally, validation can and should be conducted on additional cardiac surgery data sets.

\section*{Data availability statement}

The participants of this study did not give written consent for their data to be shared publicly, so due to the sensitive nature of the research, supporting data is not available.

\bigskip
\begin{center}
{\large\bf SUPPLEMENTARY MATERIAL}
\end{center}

\begin{description}
\item[Software:] R code and documentation will be made available in a repository at publication.
\item[Reproducibility materials:] Code, data documentation, and workflow files for reproducing the analyses will be supplied as permitted by institutional data-use restrictions.

\item[Generative AI disclosure:] ChatGPT 5.5 (OpenAI) was used to assist with code for figure formatting and presentation. 
\item[Conflict of Interest:] None declared.
\end{description}

\ifJASAanonymous
\else

\fi

\clearpage
\bibliographystyle{agsm}
\bibliography{refs}

\end{document}